# Highly Efficient Optical Structure Embedded with A multilayered dielectric filter for noise reduction in NV center diamond

**Subhankar Roy[1], Jianping Hu[2@] and Ummal Momeen M.[1*]**

*[1]Department of Physics, School of Advanced Sciences, Vellore Institute of Technology, Vellore, 632014, India.*
*[2]Applied Nuclear Technology in Geosciences Key Laboratory of Sichuan Province, Chengdu University of Technology, Chengdu, People's Republic of China.*
*[@]profjianping@hotmail.com, [*]ummalmomeen@gmail.com*

**Abstract:** In this work, we present a diamond-based optical structure integrated with a multilayer dielectric filter designed to suppress excitation light source background noise during fluorescence detection. This architecture is directly applicable to nitrogen-vacancy (NV) center diamond magnetometry, NV-based quantum information processing, and nanoscale thermometry. By integrating the multilayer dielectric filter into a diamond micro-waveguide, we substantially enhance the directional far-field fluorescence emission of the NV center at 637 nm while strongly attenuating 532 nm excitation light directed toward the collection optics. Numerical simulations demonstrate that the structure maintains a stable, directional radiation pattern that is robust against minor emitter displacements. Overall, incorporating this multilayered filter significantly reduces background noise, offering a compact and reliable approach to improve signal-to-noise ratios in diamond based quantum devices.

## 1. Introduction

Nanophotonic structures are essential building blocks for emerging quantum optical devices. Among these, architectures integrating single-photon emitters (SPEs) are critical for a wide range of quantum photonic technologies [1–4]. In recent years, diamond defect centers have emerged as preferred SPEs over quantum dots [5] and two-dimensional materials [6] due to their photostable emission under ambient conditions and long spin-coherence times [7]. Nevertheless, achieving highly directional emission with high photon collection efficiency remains a key challenge. One effective strategy to overcome this limitation is to engineer the surrounding optical architecture by embedding the SPE directly within a waveguide structure [8].

While metallic nanostructures have attracted significant interest for their strong coupling with SPEs and high emission enhancement [9,10], they suffer from severe optical losses and Joule heating that can degrade device performance [11]. Consequently, all-dielectric optical structures have gained prominence as a low-loss alternative capable of well-controlled, directional emission [12]. Diamond is an ideal host material for such low-loss photonic devices, offering a high refractive index (~ 2.4) across the visible spectrum [13] and hosting a wide variety of bright defect centers [14]. In particular, coupling nitrogen-vacancy (NV) centers in diamond to tailored photonic structures can substantially enhance photon directivity, enabling high-sensitivity magnetometry [15, 16]. However, overall device performance depends critically on three interrelated factors: directional photon emission, efficient fluorescence collection, and background noise suppression.

Broadly, two strategies are employed to achieve directional emission in dielectric structures: geometric modification for far-field optimization, and modal coupling within the photonic structure for near-field optimization. Here, we focus on far-field optimization near the zero-phonon line (ZPL) by redirecting the emission profile toward the bottom of the optical system using a solid immersion lens (SIL). Integrating an SIL onto a diamond substrate increases photon extraction within the collection aperture. While alternative geometries such as gratings, nanopillars, nanowires, and parabolic dielectric reflectors as well as horizontal substrate-collection schemes have been explored to boost collection efficiency and flux density, SIL-based designs are particularly attractive due to their low-loss and collimated radiation profiles [17]. Although some conceptual designs promise high collection efficiencies, their practical realization is often hindered by fabrication complexity. Furthermore, a critical bottleneck remains: suppressing background noise from the excitation laser during fluorescence readout to maximize the signal-to-noise ratio (SNR) and overall sensor sensitivity. Existing approaches largely overlook integrated excitation-noise suppression, and structures incorporating metallic layers (such as silver) introduce unwanted background fluorescence that further degrades signal fidelity.

To eliminate the excitation light source background noise of NV center diamond, we propose a design comprising a diamond substrate integrated with a top SIL and a bottom multilayer dielectric filter. Because stray 532 nm excitation light cannot be completely rejected even by expensive external high-performance filters, our multilayer dielectric stack provides built-in spectral filtration to suppress 532 nm leakage. Since standard photodetectors respond to both 532 nm and 637 nm wavelengths, eliminating stray 532 nm light is vital for accurate fluorescence detection at the 637 nm ZPL. Moreover, unlike metallic reflectors such as silver, these dielectric layers do not generate parasitic fluorescence. Alongside suppressing background noise and improving the SNR at 637 nm, the proposed structure enhances the far-field emission profile and exhibits wide geometrical tolerance without degrading directivity or gain. Overall, this nanophotonic architecture offers a promising platform for quantum magnetometry, quantum communications, quantum cryptography, and bioimaging.

## 2. Model descriptions

Figure 1(a) shows the schematic diagram of a complete optical system which includes incident and collection path as well. Here we consider an elliptical solid immersion lens (SIL) carved from the top of the diamond substrate. NV center as a photon emitter is placed on the top of the SIL. The SIL has been optimized to have the semimajor axis of 0.54 µm and semi-minor axis of 0.333 µm. Ellipsoid SIL over the diamond substrate is chosen to increase the photon collection efficiency from the NV center towards collection path. A multilayer dielectric stack is coated underneath the rectangular diamond substrate.

Diamond substrate is coated with $SiO_2$-$Ta_2O_5$ layer matrix underneath the substrate to reduce the far field intensity of excitation wavelength (~532 nm) of NV center. To reduce the horizontal scattered emission, the thickness is selected to be 100 nm for each layer during the optimization of dielectric stack. The thickness of the layers is optimized in such a way that the reflection loss will be minimum on the surface of waveguide at ~637nm while the radiation loss will be maximum at ~532 nm. The height of diamond substrate is 150 nm and the height of entire multilayer stack is optimized as 800 nm. The length and width of the optical structure are taken as 1800 nm and 1600 nm respectively. The dipole emitter is placed at a distance of 0.53 µm from the top of the diamond substrate. It acts as a single NV center within the ellipsoid diamond SIL. To test its tolerance of fabrication error the positioning of the dipole is chosen to vary over a region of ±50 nm from its optimized position.

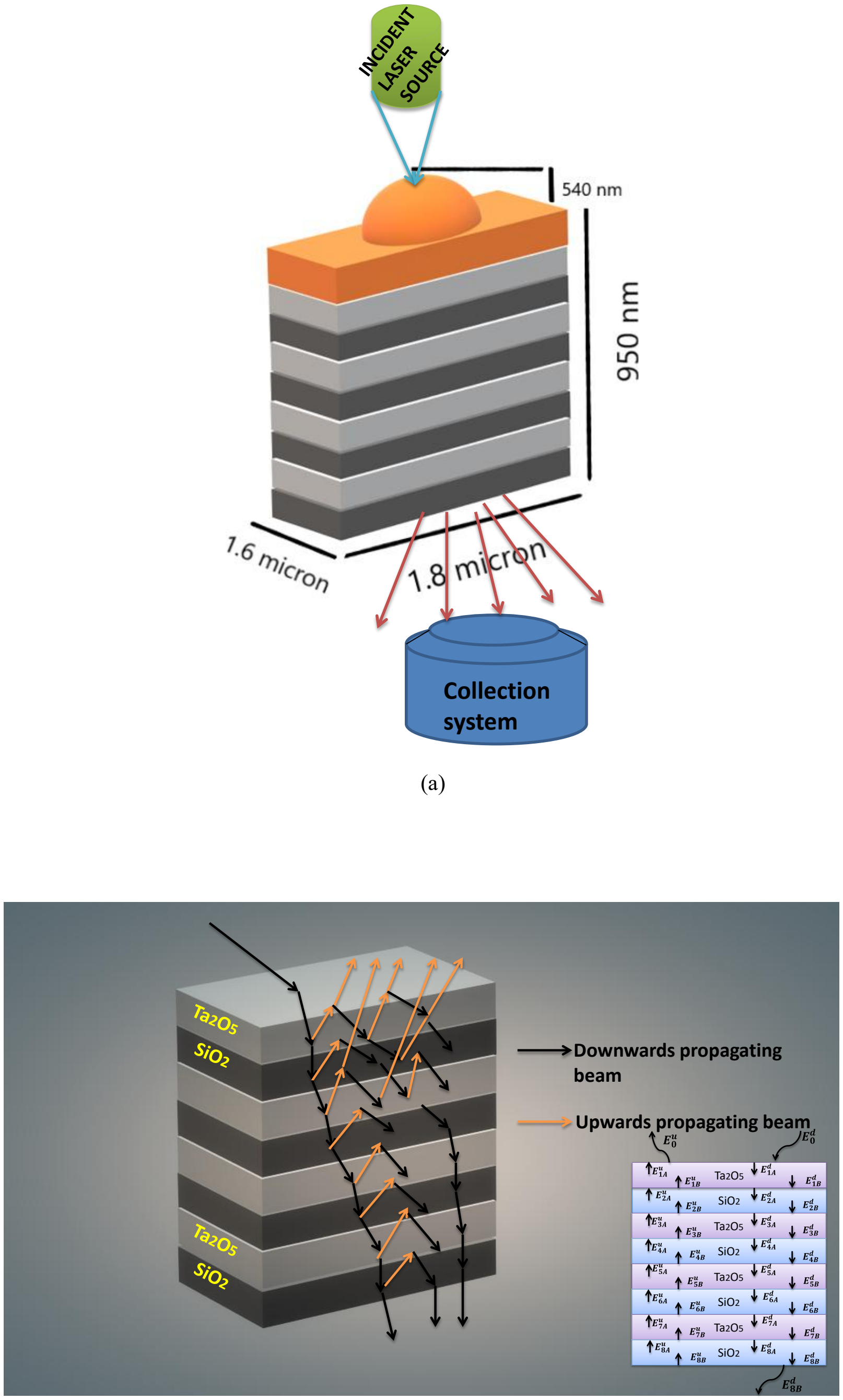

(b)

Fig. 1. Schematic diagram of the optical waveguide containing nitrogen vacancy center in diamond. (a)The optimized structure is shown here. On top of the diamond substrate a SIL has been placed which has a NV center near to its upper surface. The dielectric multi-layer filter is under the bottom of the diamond substrate. (b)Ray and field propagation inside the dielectric multi-layer stack are shown here.

The emission from the NV center coming out of the diamond substrate first encounters the first coating layer i.e. $Ta_2O_5$, when the device is exposed under green light illumination. Part of the incident beams get reflected back to the diamond substrate due to the denser medium ($Ta_2O_5$). Next, the beam travels through the second coating layer ($SiO_2$) and again get partially reflected back by the $Ta_2O_5$-$SiO_2$ interface. Depending upon the phase change at the interface the reflection beams will produce constructive or destructive interference together with the incident beams in order to achieve the desired transmission profile of the proposed filter. The alternating high and low index multilayer dielectric stack intends to reflect and transmit a specific wavelength regime which leads to remove the stray light and enhance the signal within a precise collection aperture.

Figure 1(b) explains the transmission and reflection mechanism of the dielectric stack which is embedded with the diamond based device in order to obtain our objective. Here this dielectric multilayer stack serves as an optical filter which can tune the behaviors of emission or excitation beams traveling through the layers. Some portion of light will be absorbed by the multilayer filter and the remaining radiation is reflected back which can be considered as loss. Due to the refractive index mismatch, the reflections become dominant over other losses during the propagation of a green laser (~532 nm) inside the filter. The fluorescence signal is collected through the bottom of the multilayer stack. The thicknesses of optical filter layers is optimized to filter out the background noise produced by the incident excitation light source at 532 nm. Meanwhile, the fluorescence emission from NV center at 637 nm is preferably transmissible through the multilayer filter to gain a high signal to noise ratio. These two objectives are fulfilled simultaneously with the help of this multi-layered filter design manipulating light propagation through different media (shown in Figure 1(b) inset).

## 3. Results and discussions

Theoretical simulations have been performed for the notch filter, a multilayer structure which consists of a combination of alternative dielectric layers with high and low refractive indices respectively. Mismatching of refractive indices enhances the reflection at the interface between each pair of layers at ~532 nm. This eventually assists to attain the enhancement of SNR in near ZPL region.

### *3.1 Far- field emission pattern*

The optical structure including a diamond substrate with an ellipsoid solid immersion lens is analyzed. Numerical analysis for the three-dimensional model depicts a non directional and scattered far field distribution for both incident excitation (~532 nm) and ZPL emission wavelength (~637 nm) region in the absence of the dielectric filter which is presented in figure 2. The optical filter is incorporated into the optical structure at its bottom to tune the far field radiation intensities near ZPL and incident excitation wavelengths of NV center. To reduce the far field radiation intensity near incident excitation wavelength at the collection end i.e. the bottom of the optical filter, the multilayer filter stack is introduced.

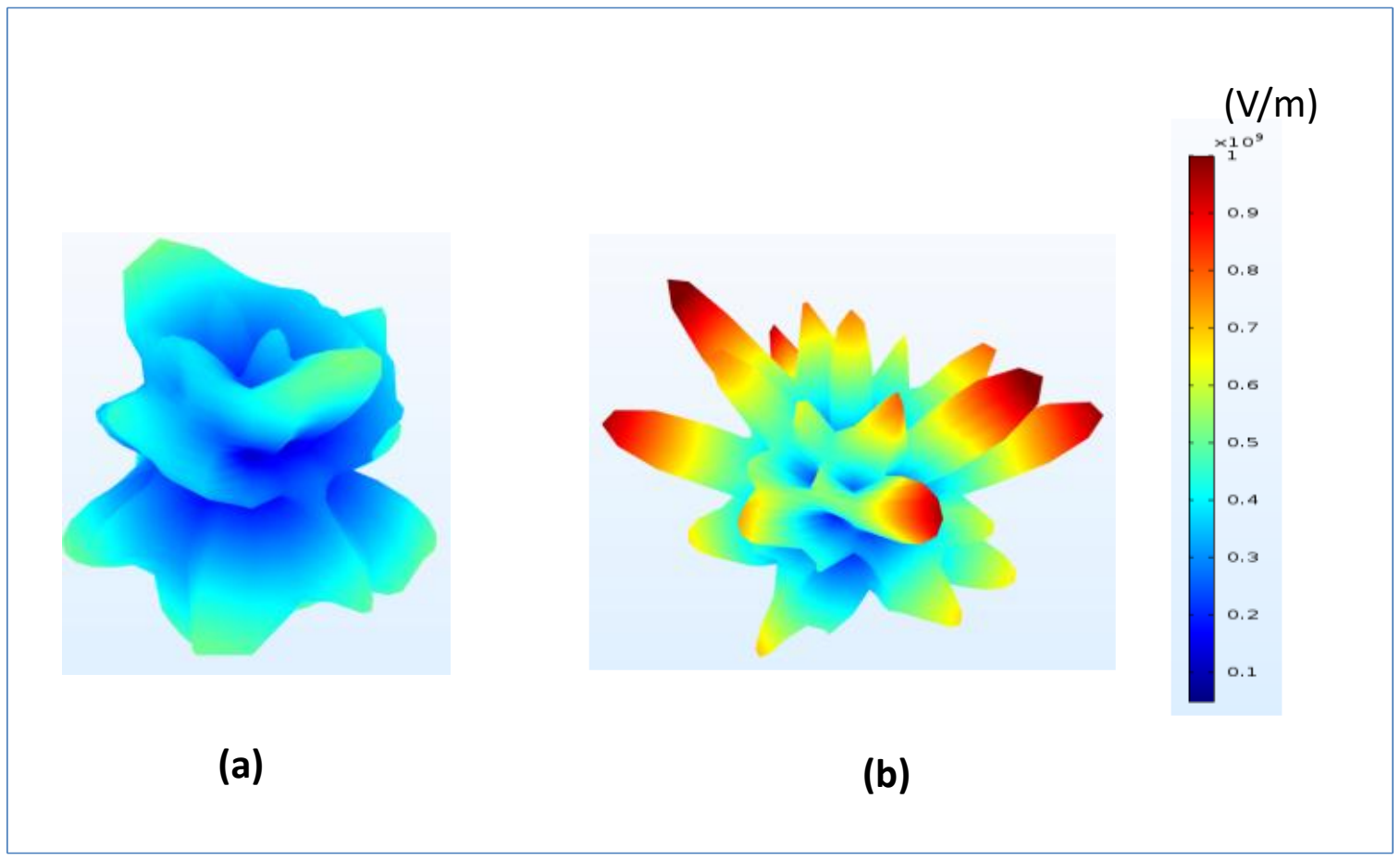

Figure 2: (a) far field emission without embedded filter structure at 637 nm and (b) at 532 nm

### *3.1.1 Improvement of far field ratio between the lights at ZPL and ~532 nm wavelengths*

In this simulation we mimic the experimental environment and our objective lens (collection system) is placed at the bottom of the optical structure as the excitation and fluorescence radiations are emitted to the downward direction. Reflection and absorption components of the propagation beam radiating out of the e-SIL is described here in terms of electric field distributions inside each interface. The analysis is done by keeping the height of our e-SIL structure constant (i.e. 540 nm). As shown in Figure 2, finite element method (FEM) simulations for our three-dimensional model depict symmetric far field distributions in both excitation and emission (ZPL region) wavelength regions. The 3D far field emission profiles in near ZPL and ~532 nm wavelength regions from the numerical analysis (FEM calculation) are compared. Simulation results exhibit the advantages of the optical structure embedded with the multi-layer filter to suppress the stray excitation light while capturing the fluorescence output emission through an objective lens within the desired numerical aperture.

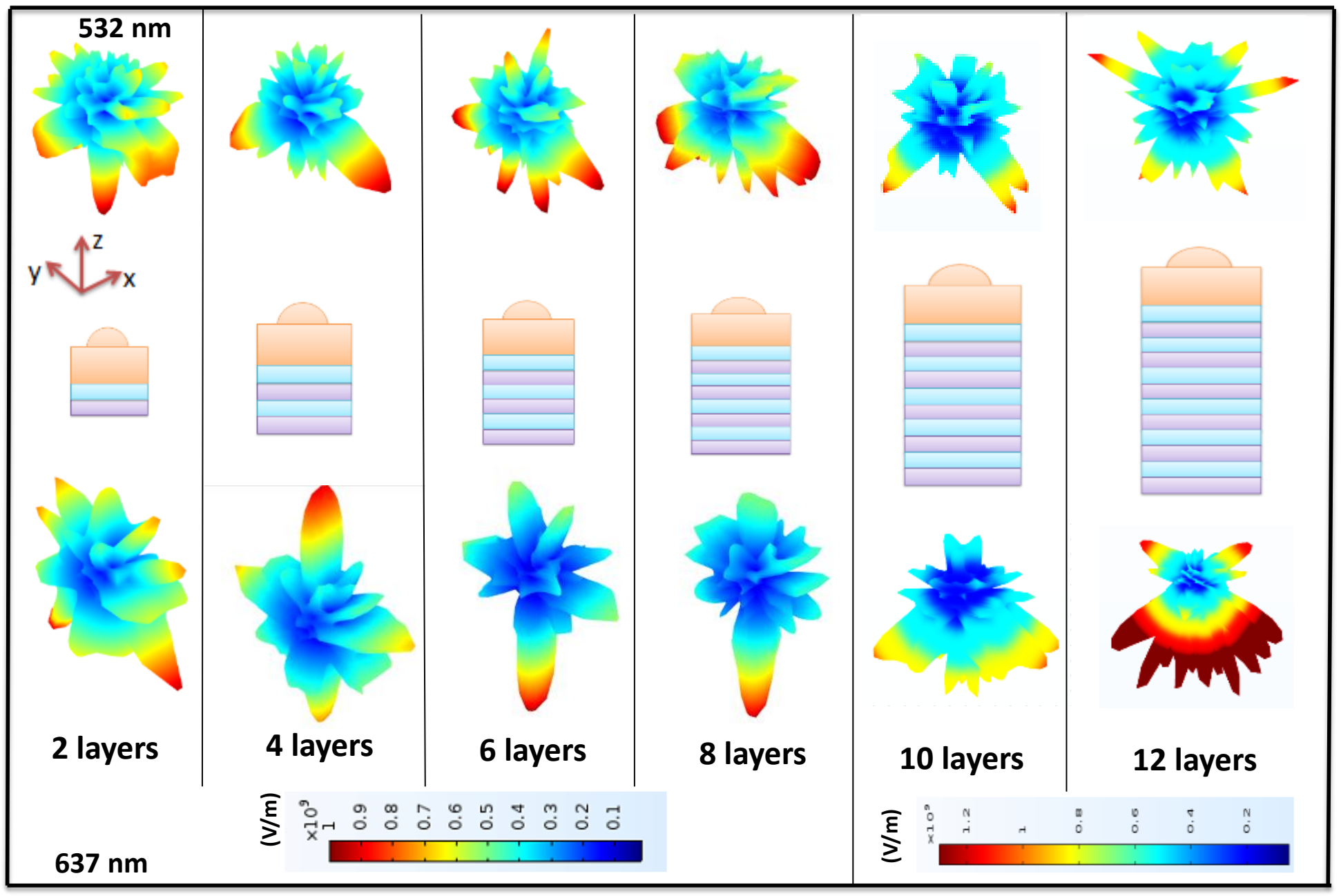

Figure. 3. Evolution of the three-dimensional far field emission pattern during the optimization of optical filter. Emissions for both wavelengths are compared when the number of layers is increased from two to twelve. We achieved our highly directional and collimated emission profile with eight layers of embedded filter structure.

Figure 3 reveals that the far field emission of this optical antenna when the dipole is excited at both the wavelengths i.e. incident excitation (532 nm) and fluorescent emission (637 nm) wavelengths respectively. A detailed evolution along with the dielectric multilayer optimization is shown here. The stepwise increment of layers evolves a drastic change in the transmission properties at both 532 nm and 637 nm. This in turn determines the discriminative elimination of 532 nm wavelength light and directional collimation of 637 nm wavelength light at the output end of the optical structure. It is found that too less layers under the SIL cannot give effective gain. Consequently, the number of dielectric layers is increased to attenuate stray emission at 532 nm while maximizing fluorescence collection efficiency at 637 nm. This helps to reduce the noise generated due to the incident excitation at 532 nm and increase the SNR at 637 nm. It is clear that if the filter has two or six layers, then the substantial emission towards collection objective lens can be observed at 532 nm. When the number of layers is four, the emission at 532 nm is almost filtered out with the desired NA but the fluorescence emission at 637 nm of the waveguide antenna is not directionally collimated towards the aperture. Instead, significant amount of directional emission propagating along the upward direction out of the antenna which is opposite to the objective lens.

Then eight alternative $SiO_2$ and $Ta_2O_5$ layers are adopted. A significant enhancement in the emission at 637 nm towards the collection aperture is observed. The background noise in terms of far field emission at 532 nm is also eliminated significantly. The stray light at 532 nm is now removed out of the given aperture of the collection path. Later we increased the number of dielectric layers in the embedded optical filter structure. With 10 layers, both stray emission at 532 nm and the fluorescence emission at 637 nm are filtered out from our collection system at the bottom of the structure. Even we increased one more pair of dielectric stack and in the case of twelve layers we obtain a highly non directional and non collimated photon emission (figure 3). After overall optimization, we concluded that our optimized eight layers dielectric stack provides the best results.

Importantly, the directional collimation of this optical filter rendering the photon collection efficiency at 637 nm is improved along with increasing number of dielectric layers. The proposed optical filter (with 8 layers of stack) is capable of improving the highly collimated fluorescence emission at 637 nm towards our collection objective aperture by removing the stray incident light emission when the device is excited at 532 nm which is one of the core significances of our work.

### *3.2 Geometrical tolerance*

Geometrical tolerance is critical for evaluating the sensitivity of an optical structure due to fabrication errors. The tolerance factors i.e. far field emission and signal to noise ratio are the key parameters for any kind of optical nanostructure design. For the device to be practically viable, the collection efficiency and far-field emission pattern must remain stable against slight shifts in the NV position. We need to take into account the fabrication tolerance error under realistic fabrication conditions into the simulation process. We now confirm our waveguide antenna is highly robust and is not susceptible to dimension variation caused by fabrication error significantly.

We investigated our optimized structure by varying the geometrical parameters. Figure 4 (a) and (b) demonstrates the variation of far field pattern when the emitter is moved vertically in both ways from the center position. The original position of emitter is at 530 nm above the substrate. We have shifted the position of emitter from 500 nm to 560 nm with respect to diamond substrate. Little deviation in the directionality of antenna is studied to test this vertical position tolerance. Figure 4(a) indicates that the far field emission pattern is always symmetric for emitter movement within a range of $\pm 30$ nm. The stability of far field emission pattern is further analyzed with the lateral displacement of NV position. We shifted the dipole emitter along parallel axis from -30 nm to 30 nm from its optimum position and found negligible variation in the gain during this sweep.

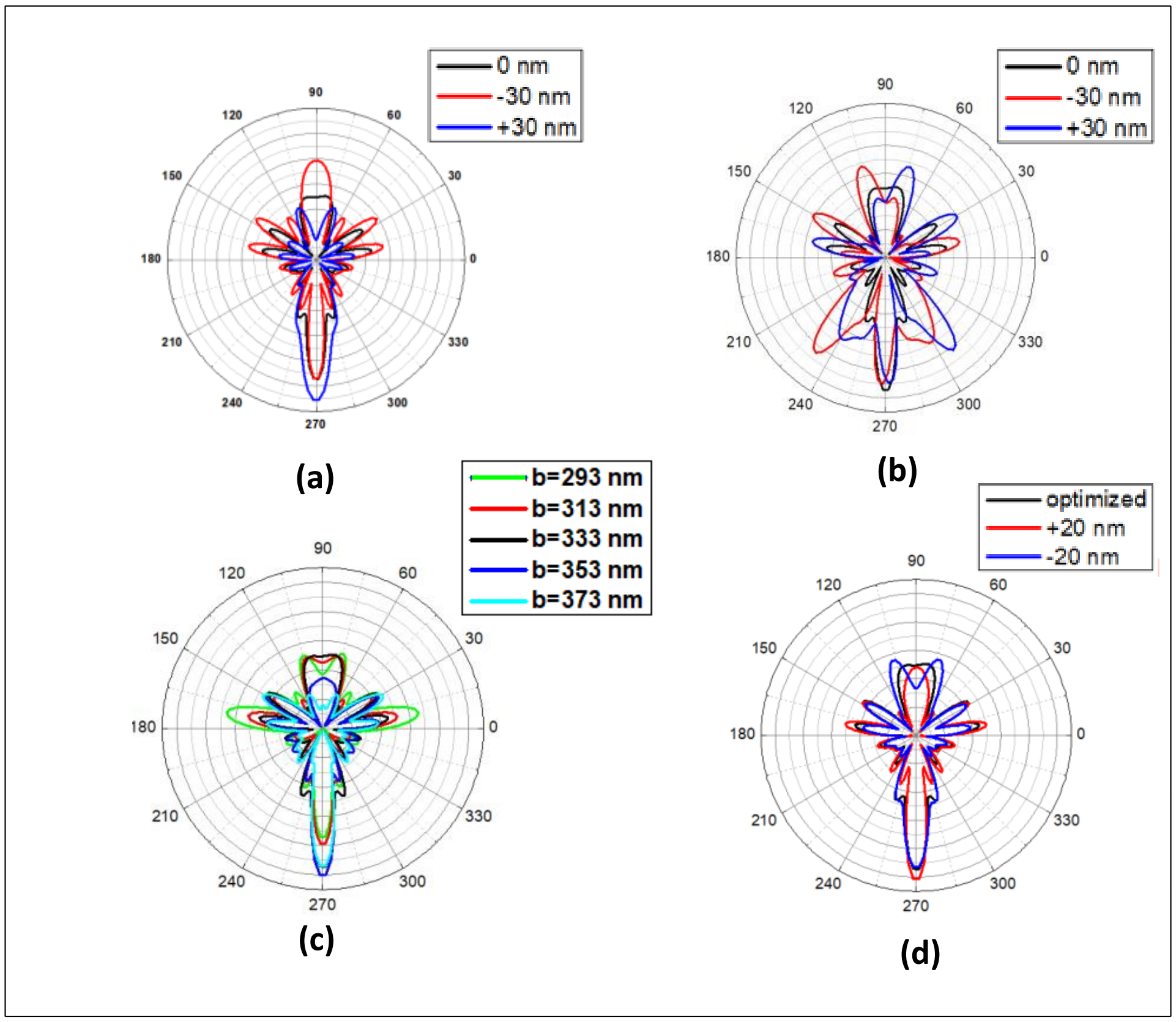

Figure 4. Variation of far field intensity pattern (at 637 nm) when the dipole is shifted (a) vertically and (b) horizontally within a range of ±30 nm from its optimal position. The polar distribution is always symmetric over this wide range of dipole shift. The variation is taken from YZ plane of the 3D geometry. (c) Far field intensity variation when the semi major axis of the e-SIL is changed within a range of ±40 nm. (d) Negligible deflection in the far field intensity variation when the height of the e-SIL is changed. Highly directional beam lies in between $220^0$ and $310^0$ in polar scale.

The device shows a good far field emission tolerance to a large NV center displacement inside the structure. The field distribution is steady and concentrated downwards within the range of $\pm 30$ nm. The device tolerance with respect to the change in semi major axis (parameter known as ‘*b*’) of the ellipsoid SIL was carried out for different ‘b’ values. This optical structure achieved a stable performance in terms of emission profile even with a wide variation of ‘*b*’ value from 0.293 µm to 0.373 µm as shown in Figure 4(c). Finally, tolerance to the variation of the height of e-SIL is depicted in Figure 4(d). To build a tolerant design we have studied the variation in emission pattern with respect to the height of our SIL.

From Figure 4(d), it can be concluded that highly directional emission pattern can be achieved even with an extensive deviation of the height of SIL. Negligible drop in the gain is observed within this variation. Overall, the highly directional and stable far field electric field distribution within the limits of the fabrication error proves the outstanding geometrical tolerance of this optical structure. This is desirable in order to achieve a highly efficient optical structure which should be less sensitive to the geometrical parameters as well as NV center movement.

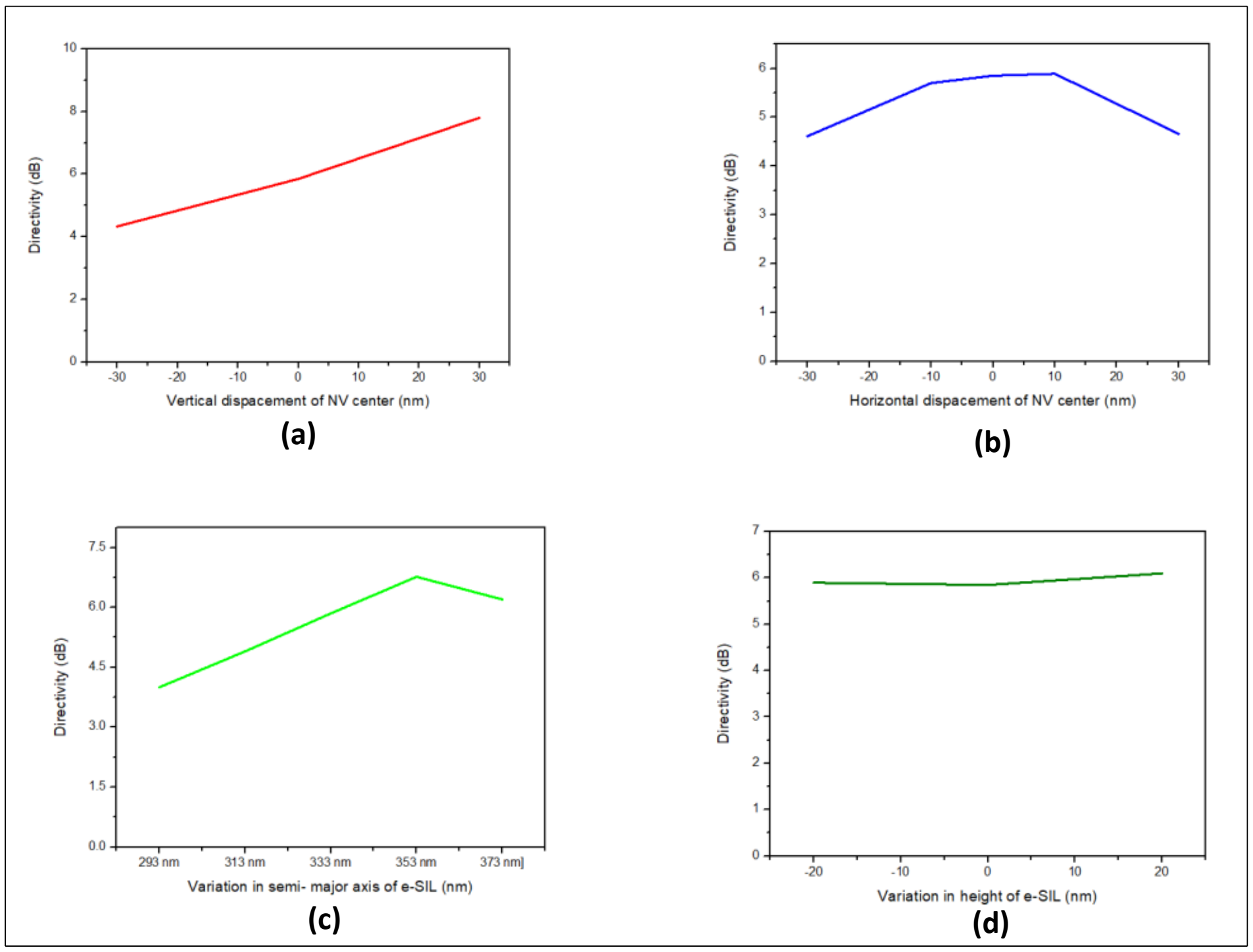

Figure 5. Directivity change when the emitter is shifted (a) vertically and (b) horizontally within a range of 30 nm. (c) Change of directivity at different values of semi-major-axis of the e-SIL. (d) The deflection of directivities with respect to different heights of e-SIL at 637 nm.

Directivity at 637 nm is a quantity to measure the photon collection efficiency of an optical antenna towards a particular direction where it is desired to be highly concentrated. It is one of the crucial parameters to evaluate the performance of an optical antenna. To quantify the directionality of the proposed optical structure, we define the directivity [18, 19] as,

$$Directivity(dB) = 10 \log \frac{I_{desired}}{I_{average}}$$

Here, $I_{desired}$ is the radiation intensity in the desired given direction and $I_{average}$ is the average value of radiation intensity over all directions.

We validate the fabrication tolerance of our optimized optical structure by analyzing how directivity varies with dipole emitter displacement and geometrical parameters. Figure 5(a) displays the variation in directivity values due to the vertical movement of NV center. A variation of 1.5 to 2 dB is obtained with the vertical shift from 500 nm to 560 nm. Therefore, it is reasonable to conclude that vertical movement within 10 to 20 nm causes marginal loss in the directivity.

It has been observed from the Figure 5(b) that this structure suffers a negligible directivity decrement (maximum reduction of $\sim 1.1$ dB) from a wide range of lateral variation of NV position from -30 nm to +30 nm. Next, the changes of directivity corresponding to the geometrical parameters are investigated. The highest directivity value is obtained when the semi-major axis (‘*b*’) value is 0.353 µm (Figure 5(c)). Nevertheless, as our target is not only to enhance the emission at 637 nm but also to reduce the stray emission at 532 nm, the value of ‘b’ is chosen to be 0.333 µm to achieve the target.

Finally, the influence of the e-SIL's height on the directivity is determined. Negligible directivity deflection as low as 0.1dB is seen (Figure 5(d)) when the height is varied by 20 nm from the optimized value. Overall, the highly directional and stable far field electric field distribution proves that this optical structure has an outstanding geometrical tolerance and less sensitive to fabrication error.

### *3.3 SNR estimation*

In addition to the tolerance factor and far field emission pattern, signal to noise ratio is also a key parameter for waveguide antenna designs. We have calculated the average power due to the incident beam and fluorescence emission beam collected through a specified numerical aperture (NA=0.96) of the collection optics.

We define the terms SNR as

$SNR = \frac{P_{637}}{P_{532}}$ ; Here, $P_{637}$ and $P_{532}$ are related to the signal power at ~637 nm and noise power at ~532 nm coupled through the aperture respectively. The intensity of the collected fluorescence is determined by many factors like quantum yield, efficiency of optical structure etc.

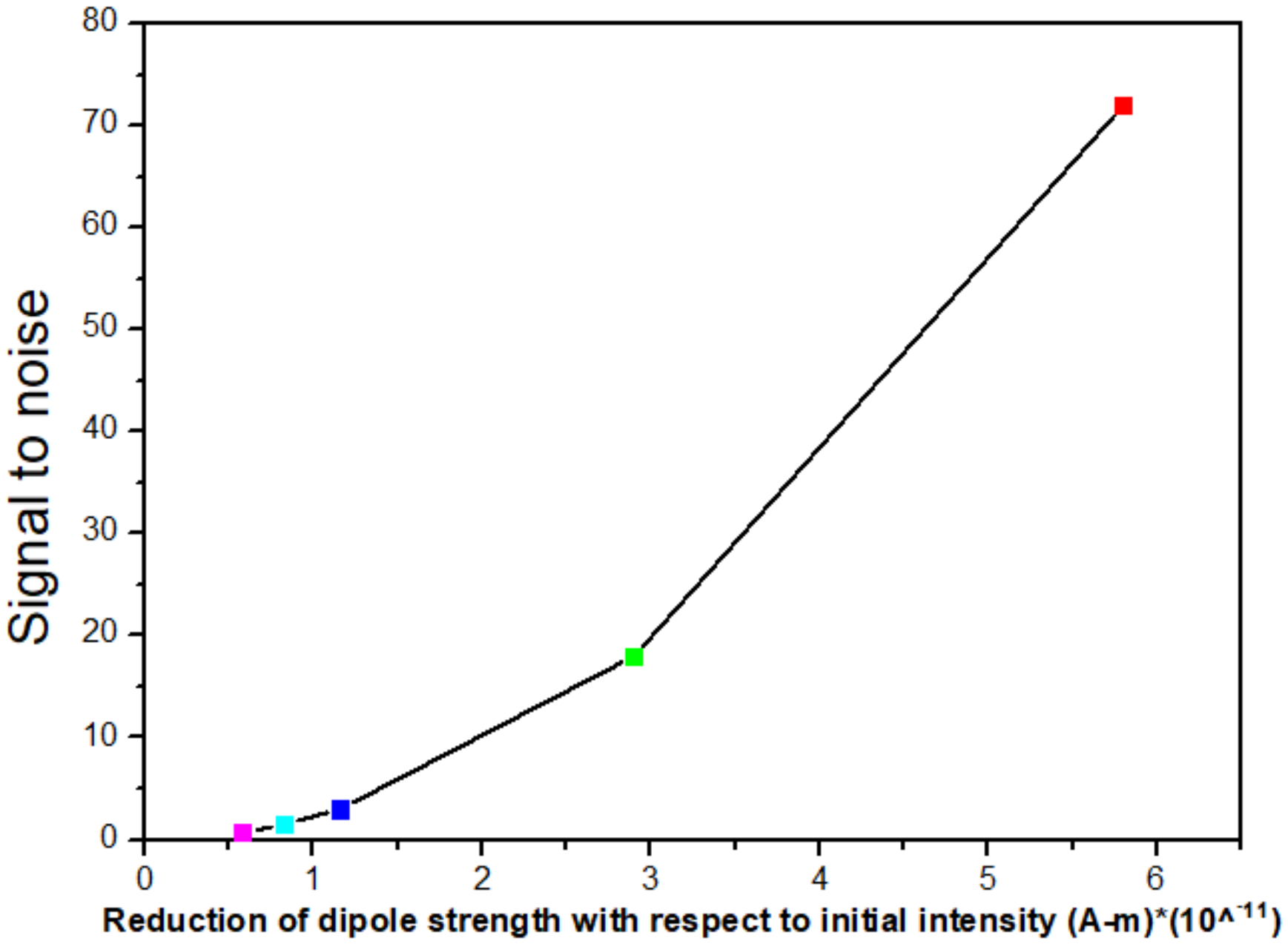

Figure 6. Variation in SNR values with the reduction of dipole strength with respect to initial beam intensity. The emission beam intensity is reduced up to 1/10 times of its initial excitation value.

In the realistic scenario of this optical waveguide antenna, several factors like quantum yield, manipulation of NV centers etc. arise to suppress the intensity of NV center emission. The optimized optical device produces a SNR value of 72 when the dipole emits maximum intensity (Figure 6). It's depicted that the SNR reaches 18 when the dipole emission intensity amplitude is assumed half of the initial intensity. Gradually we have brought down the amplitude of dipole emission from 1/2 to 1/10 times of its maximum intensity value and determined the SNR values. The SNR reaches to 3, 1.5 and 0.7 while reducing the signal strength to 1/5, 1/7 and 1/10 times of the initial maximum dipole emission strength. Even after reducing the dipole emission intensity five times lower than the initial value, the optimized structure provides a reasonably good SNR value as 3. This elucidates that the desirable performance in the presence of the dielectric coatings which effectively filtered out the noise towards collection path.

This proposed structure can diminish the excitation light source (~532 nm) background noise significantly while the dipole fluorescent emission (~637 nm) is efficiently collected to the detector. Hence, we achieved reasonably high SNR for this optimized novel optical structure.

## 4. Materials and methodology

The simulation work is carried out using finite element method (FEM) employing COMSOL Multiphysics 5.2a software package. The three-dimensional optical structures are considered for the simulations. We calculated the 3-D far field emissions. The formula used to determine the power from a dipole emitter and the power within an objective lens at the bottom of the device is defined by the surface and volume integration of Poynting vector within the cylindrical simulation area. To absorb the back reflected beam from the far field boundary, we have considered scattering boundary condition on the outer layer. The refractive index is chosen based on specific wavelengths [20, 21]. To launch a Gaussian beam pattern to a nanorange structure, we need a suitable optical design in order to analyze the emission and scattered beam. If we take the commercially available microscope design rendering for simulation, high profile server system and time-consuming calculation are required. Indeed, to avoid high computation time while achieving reasonable accuracy an equivalent optical design in nanometer range equivalent to the commercial microscope is utilized. The lens equivalent to the commercial microscope lens is incorporated in the simulation in such a way that the incoming Gaussian beam is focused on the optical dipole emitter inside the diamond substrate and it mimics the realistic experimental scenario. In addition, we place the NV center almost near the focal plane of the incoming beam to excite at an incident wavelength of 532 nm.

## 5. Conclusions

In summary, we have designed and optimized an all-dielectric nanophotonic structure for diamond nitrogen-vacancy centers that integrates a bottom multilayer dielectric filter. This architecture substantially enhances three-dimensional far-field fluorescence near the zero-phonon line while strongly suppressing stray 532 nm excitation light. By collimating the ZPL emission, the design achieves high photon collection efficiency even within a small numerical aperture, enabling simpler and more economical readout optics. Furthermore, the near-ZPL field symmetry and directivity remain stable against minor geometric variations, demonstrating strong fabrication tolerance. Supported by signal-to-noise evaluations across varying dipole amplitudes, this compact, low-noise platform is well suited for quantum sensing and quantum information applications.

## 6. Acknowledgements

The authors acknowledge DST-SERB (grant no. EMR/2016/005575) for financial assistance.